\documentclass[11pt,letterpaper]{article}
\usepackage[letterpaper,margin=1in]{geometry}
\usepackage{fontspec}
\newfontfamily\papertitlefont{lmroman17-regular.otf}
\newfontfamily\paperauthorfont{lmroman12-regular.otf}
\newfontfamily\paperheadingfont{lmroman12-bold.otf}
\usepackage{amsmath,amssymb,mathtools}
\usepackage{booktabs,tabularx,graphicx,array,ragged2e}
\usepackage{microtype}
\usepackage{needspace}
\usepackage[unicode,hidelinks]{hyperref}
\usepackage{titlesec}
\usepackage{url}
\hypersetup{pdftitle={Nominal Independence: Correction, Corroboration, and Trust in LLM Multi-Agent Systems}, pdfauthor={Amir Konigsberg}}
\titleformat{\section}{\paperheadingfont\fontsize{14.35}{17}\selectfont}{}{0pt}{}
\titlespacing*{\section}{0pt}{16pt}{8pt}
\titleformat{\subsection}{\normalfont\bfseries\fontsize{11}{13.5}\selectfont}{}{0pt}{}
\titlespacing*{\subsection}{0pt}{12pt}{5pt}
\renewcommand{\arraystretch}{1.15}
\begin{document}
\thispagestyle{plain}
\vspace*{7pt}
\begin{center}
{\papertitlefont\fontsize{17.28}{20.5}\selectfont Nominal Independence: Correction, Corroboration, and\\[0pt] Trust in LLM Multi-Agent Systems\par}
\vspace{17pt}
{\paperauthorfont\fontsize{12}{14}\selectfont Amir Konigsberg\\ Oxford University\\ Institute for Ethics in AI\par}
\vspace{20pt}
{\fontsize{10}{12}\selectfont\bfseries Abstract\par}
\end{center}
\vspace{-1pt}
\begingroup
\fontsize{10}{12}\selectfont
\setlength{\leftskip}{27pt}
\setlength{\rightskip}{27pt}
\setlength{\parindent}{11pt}
\setlength{\parskip}{0pt}

Multi-agent AI systems divide work among language-model agents in specialised roles, with some agents checking others' work. The arrangement borrows an expectation from human collaboration: that distinct participants bring distinct expertise, so that one catches the errors another misses. We argue that dividing work in this way does not, by itself, justify greater confidence in the results. Agents may share models and information, and a later agent may accept, unexamined, an earlier agent's understanding of the task. Agents in separate roles may be only nominally independent: independent in name, yet liable to the same errors. As such systems enter healthcare, finance, and public infrastructure, a shared error can travel unchecked through long chains of automated work and affect many people. We develop an error-relative account that follows how errors arise, spread, and are caught or corrected across a workflow. On this account, collaboration can correct a result, or corroborate it with further evidence that it is right, and either can occur without the other. It can also do harm, by passing errors on or spoiling correct work. We show that each agent's accuracy, and how often agents reach the same answer, do not always reveal what a reviewing agent's endorsement is worth. We propose evaluations that trace errors through a workflow, test reviewing agents against known faults, and compare multi-agent workflows with single agents given equal resources. An agent's approval warrants additional confidence only when it has been shown to distinguish sound work from work containing relevant errors, not simply because the agent was assigned to review it.
\par
\endgroup
\vspace{11pt}
{\fontsize{11}{13}\selectfont\textbf{Keywords:} multi-agent AI; LLM agents; nominal independence; correlated errors; corroboration; AI oversight\par}
\vspace{6pt}
\section*{1. From Division of Labour to Dependable Collaboration}

Contemporary multi-agent LLM architectures distribute tasks among specialised computational roles. A planner may decompose a request into tasks, a retrieval agent may find relevant material, a coding agent may implement a solution, and a reviewing agent may check the result. Their contributions are combined through handoffs, shared context, and orchestration rules. This arrangement can make complex work possible where a single model invocation would struggle. It also appears to offer a straightforward route to greater reliability: mistakes overlooked by one agent might be detected by another. The appeal of multi-agent collaboration is thus not simply that more agents can undertake more work, but that distributing responsibilities seems to create opportunities for scrutiny and correction. The arithmetic behind this expectation is simple. If each of three reviewers misses a given error one time in ten, and one reviewer's miss has no bearing on another's, the error gets past all three only one time in a thousand (1/10 \ensuremath{\times} 1/10 \ensuremath{\times} 1/10 = 1/1,000). But if the three share the same blind spot, so that they all miss the same errors, it gets through one time in ten, exactly as it would with a single reviewer.

The expectation draws partly on human collaboration, where people can bring different knowledge, skills, and evidence to a shared task. Software developers, testers, and code reviewers may, for example, examine the same code against different requirements. Yet the benefit comes from the differences in what each of them knows and looks for, and the job titles themselves contribute nothing. If the developer, the tester, and the reviewer all share the same faulty assumption about what the code is supposed to do, the error can pass through all three roles unnoticed. With LLM agents this distinction between holding a role and bringing a different capability to it is especially important, because different roles may be created by prompting instances of the same underlying model. The division of work is visible in the architecture; whether the agents differ in the errors they make is harder to establish.

Consider a system tasked with implementing a retailer's refund policy. One agent, acting as developer, writes a refund rule allowing customers to return purchases within 30 days, provided they have a receipt issued by the retailer. Another agent creates tests, checking, for example, that a refund requested after 20 days is accepted when a retailer's receipt is provided, and that a request made after 40 days is rejected. A third agent authorises the end result for deployment once the tests have passed, relying on the testing agent's report.

Suppose the developer overlooks a clause permitting receipts from approved third-party sellers. A testing agent that checks the implementation against the original policy may discover the omission and prompt a correction. But if the testing agent derives its tests from the developer's summary, it may inherit the same misunderstanding. The software can then pass every test and receive approval despite failing the policy. Both workflows visibly include development, testing, and sign-off. But only the first identifies the relevant error. What is important here is whether the later stage can test the assumptions on which the earlier work depends, rather than just reproducing them.

Recent empirical work shows that overlapping errors cannot be dismissed as an edge case. In a study of more than 350 language models, Kim et al. (2025) found that when two models were both wrong, they chose the same incorrect answer about 60\% of the time on average on one benchmark, and that this similarity extends to larger and more accurate models, including models from different providers or with different architectures. Using different models therefore does not ensure that one will catch the errors of another. Section 2.2 discusses this evidence in more detail.

We use the term \emph{nominal independence} for situations in which agents are separated into distinct roles without any established separation in their vulnerabilities to error. The independence is nominal rather than established because it exists in the names and roles the agents are given, such as \emph{developer}, \emph{tester}, and \emph{reviewer}, while the agents themselves may still share the same models, the same information, and therefore the same blind spots. Nothing in the assignment of roles, in other words, tells us whether we are in the first of the two cases described earlier, where the reviewers' misses are unrelated, or in the second, where they miss the same errors.

Under nominal independence, the same mistaken assumptions can persist across agents and across successive stages of a workflow. At the heart of the issue is a gap between how work is divided among agents, which can be readily observed, and what that arrangement actually contributes to the correctness of the result or to the evidence for trusting it. Separate agents thus establish that work was distributed, not that it was independently checked.

In response, we develop what we call an \emph{error-relative} account of collective reliability. The account follows the errors to which a workflow is vulnerable. It asks how they enter, whether through the framing or division of tasks, the work of individual agents, or the handoffs between them, and what happens to them further along, where they may be inherited and reinforced or exposed and corrected. Our aim is to establish the conditions under which each of these outcomes arises, and what each means for the reliability of the final result.

The account distinguishes two ways in which collaboration between agents can add value. The first, which we call \emph{correction}, works through interaction: successive rounds of review and revision can allow agents to identify mistakes and improve the result. The second, which we call \emph{corroboration}, concerns the evidence provided when one agent endorses another agent's work, which may give us an additional reason to accept the result. The two depend on different conditions, and neither can be inferred from the other. An endorsement, in particular, may provide little evidence that the work is correct when it rests on the same mistaken assumptions as the work it evaluates. These distinctions offer both a conceptual framework for understanding the reliability of multi-agent systems and a practical basis for evaluating them.

Dependence among judgments and the recurrence of shared errors are longstanding concerns in social epistemology, in ensemble learning, and in research on fault-tolerant software going back several decades (Goldman, 2001; Eckhardt \& Lee, 1985; Knight \& Leveson, 1986). Contemporary LLM workflows give these concerns a distinctive form. Agents can be assigned different roles while sharing underlying models, assumptions about the task, and information inherited from earlier stages, and their assessments can then be used to validate results and authorise actions, sometimes without independent human review. How shared errors behave within such interactive workflows remains an open empirical question, and our account identifies what would need to be examined in order to answer it.

Closest to our concern is recent work on review and agreement among AI agents. Kao (2026) argues that a reviewer can supply another judgment without supplying an independent basis for it, and proposes separating production from review in framing, evidence, mechanism, and authority. Bara (2026) shows that the content of agents' reports cannot by itself reveal whether those reports rest on independent evidence. Building on these concerns, we examine how errors arise, spread, and are addressed within multi-stage AI workflows. We distinguish two claims often conflated: that interaction improves a result, and that another agent's endorsement supplies additional evidence of correctness. The formal analysis establishes when the latter inference is warranted; the error-relative framework sets out how to evaluate both contributions and the tasks over which the evidence supports them.

The paper proceeds as follows. Section 2 sets out the sources of shared error in multi-agent workflows and the evidence for them, and Section 3 presents the error-relative account. Section 4 analyses corroboration, using simple formal cases to show why the evidential value of an endorsement may remain undetermined even when we know how accurate each agent is and how often the agents agree. Section 5 turns to correction, and to the trade-off that arises when shared information helps agents identify and repair errors but makes their later agreement less informative. Section 6 asks how far evidence of reliability gathered on one set of tasks extends to others. Section 7 draws out the implications for cases in which one agent's approval authorises another agent's work. Section 8 responds to objections, and Section 9 concludes.

\section*{2. Nominal Independence and the Sources of Shared Error}

\subsection*{2.1 Roles, models, and error mechanisms}

In human teams, different roles usually reflect differences in expertise or in access to evidence, and it is these differences that allow one person to identify mistakes that another might overlook. In LLM-based systems, different roles may be created by assigning different instructions to instances of the same model, and a difference in instructions does not establish that one instance can identify mistakes that another would miss. Choosing agents built on models from different providers does not ensure this either, because distinct models may still misunderstand the same task requirements or make the same errors. An account of when multi-agent collaboration improves reliability must therefore begin with the errors to which such a system is vulnerable, and with where those errors come from.

An agent's vulnerability to error can arise both from \emph{what it brings to a task} and from \emph{what happens as the workflow unfolds}. Agents are built on underlying models whose training and architecture shape what they are capable of and how they respond to the tasks they are given, so agents that use the same model may be prone to similar mistakes. Further dependencies can arise as agents exchange results and work through the successive stages of a workflow. An agent may rely on an earlier output, inherit an incomplete or inaccurate summary, or accept an intermediate result without checking the information on which it is based. Mistakes that originate at one stage can in this way be carried forward, reinforced, or built into the work of the agents that follow.

Yet shared information can also give agents the opportunity to identify and correct earlier mistakes, as in the first version of the refund-policy example, where the testing agent went back to the original policy. Shared information therefore cuts both ways, and what matters is whether in a given case it allows errors to persist or helps agents to correct them.

So far, we have considered how agents can become vulnerable to the same mistakes through shared models, shared information, or their interactions with one another. Yet sometimes it is the tasks themselves that lead several agents to fail at once. Take a software system responsible for preparing the staffing schedule of a hospital, which has to account for the availability of the staff, the personnel and qualifications required in each shift, minimum rest periods, and limits on consecutive shifts. Several agents working independently might come up with schedules that satisfy most requirements yet overlook the same conflict between the required staffing coverage and mandatory rest periods. A difficult task can therefore cause several agents to fail in the same way, even when they never exchange information or see one another's work. Studies of independently developed conventional software document this pattern (Eckhardt \& Lee, 1985; Knight \& Leveson, 1986), and we return to it in Section 6.1.

The key implication of nominal independence is that we cannot tell how well agents can detect one another's mistakes simply by looking at how they are organised or which models they use. Whether a workflow is reliable has to be checked directly, by looking at what actually happens to errors as they pass through it. We use the term \emph{errors} broadly, to include not only incorrect results but also omissions, misunderstandings, inaccurate or incomplete information, and other failures that prevent a task from being completed as instructed or a result from meeting its intended requirements. What we need to determine are the conditions under which agents can identify, respond to, and correct errors when they occur or when they propagate through a workflow, including those that may have gone undetected at earlier stages.

\subsection*{2.2 Evidence from model diversity and algorithmic monoculture}

Kim et al. (2025) provide empirical evidence of the extent to which errors can overlap across distinct language models. As noted in Section 1, when two models in their study both answered a multiple-choice question incorrectly, they selected the same wrong answer about 60\% of the time on the HELM benchmark. This reinforces the concern that using different models does not necessarily provide the diversity of errors needed for agents to scrutinise one another effectively.

They also show that shared errors do not disappear as models improve. More accurate models make fewer mistakes, but the mistakes they still make tend to be the same ones, even when the models come from different providers or have different architectures. This matters for two common ways of trying to strengthen review in a multi-agent system. One is to replace the reviewing agent with a more capable model. The other is to draw agents from different developers, for example by pairing an agent built on one of Anthropic's models with a reviewer built on one of OpenAI's or Google's. Neither guarantees that the reviewer will catch what the first agent missed, because a stronger reviewer, or one from a different developer, may fail on the very same cases. What these choices are worth depends on whether the reviewer can detect the particular mistakes that the other agent makes.

More recent evidence points the same way for tasks that resemble review, in which a model has to decide whether to approve or reject an item put in front of it. Li and Hai (2026) analyse the votes of 28 models on tasks of this kind, covering fact verification, the checking of mathematical solutions, code review, and judgments of truthfulness, and find substantial correlation in errors even between models from different families. They also note that when models' errors coincide more often on items that should be rejected than on items that should be approved, unanimous approval can be weaker evidence of quality than it appears.

A closely related line of work concerns what has been called algorithmic monoculture: a situation in which many separate decision-makers, such as employers screening job applicants, come to rely on the same algorithm or model, so that their decisions, and their mistakes, become alike. The term borrows from agriculture, where a field planted with a single crop can be lost to a single disease. Kleinberg and Raghavan (2021) show that when competing firms rank candidates with the same algorithm, the overall quality of their decisions can fall even when the shared algorithm is more accurate than the methods it replaces. Creel and Hellman (2022) draw out the consequence for the people being assessed: a candidate wrongly rejected by one decision-maker is likely to be rejected by all of them. Bommasani et al. (2022) examine the consequences empirically, and find that systems built on shared training data tend to fail the same individuals.

Multi-agent systems introduce a further source of dependence through evaluation. Research on LLM judges finds that models can favour outputs they have generated themselves over those of other models (Panickssery et al., 2024) and favour outputs resembling their own (Goel et al., 2025). They can also favour models that were trained on data generated by the judge itself, by a model derived from the judge or from which the judge was derived, or by another model from the same family (for example, data generated by GPT-4o and judged by GPT-4-turbo; Li et al., 2026). This last effect is strongest when the two are the same model and weakens as the relationship becomes more distant. These findings show that the model performing a check may be biased in favour of the model whose work it is checking. Within a workflow, dependence can also arise from the information that passes between stages, and not from model similarity alone.

Agents acting early in a workflow may establish an interpretation of the task that later agents adopt, including the assumptions on which it rests. As a result, an initial error may shape both what the system produces and how other agents subsequently evaluate it. This gives rise to a form of \emph{intra-workflow monoculture}: a shared basis for judgment that persists across stages of a workflow, even when those stages appear to provide independent scrutiny.

The distinction between these two sources of dependence, similar models and shared information, is important for interpreting existing studies. Kim et al. examine models working separately, and research on LLM judges identifies biases in evaluation, but neither establishes what an agent's endorsement contributes after agents have exchanged and built on one another's work. The error-relative account therefore asks how an approval relates to correctness, what information it draws upon, and what the person relying on it already knows.

\section*{3. An Error-Relative Account of Collaboration}

\subsection*{3.1 The object of evaluation}

Terms such as \emph{collaboration}, \emph{specialisation}, and \emph{review}, when applied to AI agents, suggest distinct sources of expertise and scrutiny, as they would in a human team. Yet agents described in these terms may be instances of the same model, work from the same information, or rely on one another's outputs. These labels describe how responsibilities are allocated among the agents, and they do not give us grounds to believe that errors will be detected. In assessing how reliable a multi-agent system is, we therefore look past the roles assigned to its agents and follow the task itself, through the successive stages by which the system attempts to complete it.

Each task has its own requirements, its own inputs, and its own standards against which performance and outcomes can be evaluated. A system handling customer refunds, for example, may receive a customer's request, their transaction history, and the company's refund policy, and its performance can be judged by whether it reaches and implements a decision consistent with that policy.

Following a task through a system means following its workflow, that is, the stages through which the task is carried out. A workflow may involve stages that produce intermediate work, pass information from one stage to another, evaluate decisions and outcomes, revise plans or actions, and authorise subsequent steps. These stages may run one after another, in parallel, or in repeated cycles of review and revision, and they need not correspond one to one with agents: the same agent may take part in several stages, while a single stage may involve multiple agents or tools.

Assessing the reliability of such a workflow means examining how each stage uses the information available to it, whether errors can arise or go undetected there, and what consequences they may have for the work that follows. This approach applies whether the workflow uses multiple instances of the same LLM, different models, or combinations of language models and executable tools.

What counts as an error has to be understood in relation to the requirements and standards of the task, and so an error need not be a false factual statement. In software development, it might be an implementation that fails to meet a requirement. In scheduling, it might be a constraint that an agent has overlooked or misunderstood. In research, it might be the attribution of evidence to a claim that the evidence does not actually support, a problem documented in recent studies of multi-agent research systems (Hirsch et al., 2026).

Errors are not equally easy to identify across all tasks. Some tasks have clearly defined requirements against which performance can be assessed. Others involve judgments about quality, where the standards may be partly subjective or where several objectives may compete with one another (think of a reply to a complaint that has to be both firm on policy and sympathetic). In such cases, the relevant standards need to be made explicit, including what would count as a failure and which trade-offs are acceptable, because only then is it possible to say whether the workflow has produced an error.

To assess the reliability of a multi-agent workflow, we propose an error-relative analysis that examines four aspects of how errors arise and affect the work being performed.

The first relates to \emph{vulnerability}, and covers the kinds of mistakes that each stage is liable to introduce, given the task it performs and the information available to it. The second is \emph{propagation}, where the question is how likely it is that an existing error is carried forward or influences later work and decisions. The third, \emph{detection} and \emph{response}, involves establishing whether a particular stage in a workflow can recognise errors of the relevant kind, and whether the workflow takes appropriate action once such errors have been identified. The fourth concerns the \emph{introduction of new errors}, and asks whether attempts to review, revise, or improve existing work, or the arrival of new information, create mistakes that would otherwise not have occurred. All four depend on the particular task, the conditions under which it is undertaken, and the information available at each stage, and none of these can be inferred simply from the identity of the participating agents or the roles assigned to them.

The same workflow can therefore be effective against one family of errors and ineffective against another. A testing agent may be good at finding syntax defects but systematically overlook a mistaken interpretation of a policy that the developer has adopted. The framework does not demand that agents' errors be completely independent, an ideal that complex workflows can rarely satisfy. Its purpose is to establish which errors each stage can identify or correct, which errors may persist or be introduced through its involvement, and what evidence is needed to determine whether that stage actually improves the result or provides additional grounds for trusting it.

The four-part analysis set out above can also guide the practical evaluation of multi-agent systems, and it does not require evaluators to identify every possible error or to reconstruct every interaction between agents in a workflow. Evaluators can begin with a representative set of tasks (such as processing refund requests under different policy conditions), identify where important errors are likely to arise (such as overlooking a policy exception for third-party receipts), and examine how those errors affect subsequent work (for instance, whether the omission is carried into the tests and ultimately approved).

In controlled tests, errors can be deliberately planted in intermediate results to see whether later stages correct them or allow them to persist, and reviewing stages can be presented with correct work alongside work containing known errors, to establish how reliably they tell the two apart. Observations from actual runs of the workflow can complement these tests. Section 5.2 sets out how the resulting evidence can be used to compare a workflow with its alternatives.

\subsection*{3.2 Two contributions, with different grounds}

When one agent reviews another's work, the review can contribute in two different ways. A reviewing agent may find that proposed code violates a requirement and prompt the coding agent to correct it. Alternatively, it may check an already correct implementation against the original specification and run an additional test, giving the person approving deployment stronger grounds for confidence about the software being ready without changing the code. The first contribution, correction, improves the result; the second, corroboration, provides evidence that the result is correct. Neither guarantees the other.

Take the first contribution. Identifying an issue in the workflow, whether an outright error or a deviation from instructions, does not necessarily lead to an improvement in the final outcome. A reviewing agent may identify a mistake that is never addressed, or prompt a revision that introduces a new error into work that was already correct. The fact that work has been reviewed, criticised, or revised therefore tells us little about whether it has improved. To establish that it has, we need evidence that the reviewing agent's involvement makes successful outcomes more likely, ideally through comparisons with workflows that do not include the same intervention.

The second contribution concerns the evidence that a review provides about work that has already been done. An approval can serve as additional evidence that the work meets the relevant requirements, and how much confidence it warrants depends on how reliably the reviewing agent can tell correct work from faulty work. It also depends on whether the review tells the person or organisation relying on it anything they did not already know. If the reviewer merely repeats the producer's interpretation of a task, or reports the outcome of a test whose results are already known, its approval may add nothing, even when the work is entirely correct.

Shared context complicates the relationship between these contributions. Seeing an earlier agent's explanation may help a reviewer find a mistake, but it may also lead the reviewer to adopt the same mistaken assumptions, so that the resulting approval becomes less informative even when discussion helps correct the work. Section 5 examines this tension.

Evaluating a multi-agent workflow therefore requires separate evidence for correction and corroboration. Whether interaction improves results can be tested through repairs, corruptions, and comparisons with matched alternatives. Whether endorsement adds grounds for confidence depends on how approval relates to correctness, given the observer's existing information. Neither claim follows from the number of agents or the frequency of their agreement. Section 4 examines endorsement, and Section 5 examines correction.

\section*{4. Agreement, Error, and Evidential Support}

An agent's endorsement of another agent's work, whether it takes the form of approval, agreement, or a favourable rating, is often treated as an additional reason for trusting the result. Frameworks such as ChatDev assign programmer, reviewer, and tester roles to LLM agents, and then accept a piece of code once the programmer and its reviewer or tester reach consensus on it (Qian et al., 2024). Google's AI co-scientist, introduced in February 2025, has other agents critique the hypotheses it generates and compare them against one another in head-to-head contests, and it uses the ranking that results as its own measure of their quality (Gottweis et al., 2025). A separate system, the AI Scientist developed by Sakana AI, scores the research papers it writes with an automated LLM reviewer instructed to act as a conference area chair (Lu et al., 2026). Yet whatever value such systems bring, an endorsement of this kind cannot be taken at face value. Two agents may agree because both are right, because both make the same mistake, or because one adopts the other's assumptions. Their agreement may look the same from the outside in all three cases, even though what it is worth as evidence differs.

Agreement thus provides evidence only insofar as it tells good work apart from bad. For a task with a definite answer, this means distinguishing correct results from incorrect ones. For work such as a hypothesis or a research paper, which is not simply right or wrong, it means distinguishing work that meets the relevant standard from work that falls short of it. In what follows we speak of correct and incorrect work for brevity, but the argument applies in both cases. A reviewer that approves faulty work as readily as sound work gives us little reason for greater confidence. The question is how the endorsement behaves relative to error, given the information already available to the person relying on it.

How accurate each agent is, and how often the agents agree, do not always tell us how an endorsement behaves in this respect, even when both figures are known. The rest of this section shows why, and it does so in stages. We start from the simplest case we can construct, in which two agents answer the same questions, and state precisely the condition under which agreement is informative (Section 4.1). The case is deliberately stripped down. We then reintroduce, one at a time, the complications that real-world systems bring. Section 4.2 first establishes a positive case in which agreement supports correctness even without independent judgments. Sections 4.3 and 4.4 then show what accuracy and agreement records can leave unresolved, both for agreement in general and for a particular endorsement. Section 4.5 examines how the relevant class of tasks changes the inference, and Section 4.6 explains why shared information and deference must be assessed relative to what the observer already knows. Each step is assessed against a single criterion: whether learning that the agents agree provides additional reason to trust the result. Proofs appear in Appendix A. Readers who are less interested in the formal detail can skip Sections 4.1 to 4.6, which are the more technical part of the paper, and go directly to Section 4.7, which summarises the results and what they imply.

\subsection*{4.1 A minimal model of endorsement}

Suppose two agents, A and B, each answer the same set of questions. Each question has a definite correct answer (there may be several ways of answering it incorrectly). If both agents are right, their answers will necessarily agree, but they may also agree when both are wrong. The agents need not work independently. They may draw on the same information, or one may have seen the other's answer before responding.

In this setting, there are five possible outcomes for each question. Both agents may be right (\emph{c}). Both may be wrong \emph{and} give the same incorrect answer (\emph{s}). Both may be wrong but give different incorrect answers (\emph{d}). Or only one of them may be right, either A alone (\emph{x}) or B alone (\emph{y}).

Each symbol stands for the probability of that outcome across the questions being evaluated, with the sum of the probabilities being one. From them we can work out how often each agent answers correctly and how often the two agree. Agent A is correct whenever both agents are right or A alone is right (\(p_{A} = c + x\)), and agent B is correct whenever both are right or B alone is right (\emph{p\textsubscript{B}} = \emph{c} + \emph{y}). The agents agree whenever they are both right or both give the same wrong answer (\(a = c + s\)).

Now suppose that A has given an answer and B agrees with it. Does our knowing that B agrees give us a \emph{stronger reason} to believe that A's answer is correct? A's overall success rate, \(p_{A}\), is our starting point for estimating the probability that its answer is correct. Among the cases in which A and B agree, however, the probability that their shared answer is correct is \(c/a\). If this is greater than \(p_{A}\), then B's agreement provides additional evidence that A is correct. If the two are equal, the agreement adds nothing to our confidence. And if \(c/a\) is smaller than \(p_{A}\), learning that B agrees actually gives us reason to be less confident in A's answer.

The comparison just made, between how often A is right overall and how often A is right when B agrees, can also be put in terms of how B behaves. Their agreement counts as evidence in favour of A's answer if B is more likely to agree with A's correct answers than with its incorrect ones, and counts against it if the reverse holds. If B agrees just as readily when A is wrong, the agreement provides no additional evidence.

This relationship can be expressed as a likelihood ratio:

\(LR = \frac{P(agree \mid A\ correct)}{P(agree \mid A\ wrong)} = \frac{c/p_{A}}{s/\left( 1 - p_{A} \right)}.\)

Agreement provides additional evidence of correctness when \emph{LR} \textgreater{} 1, that is, when B is more likely to agree with A's correct answers than with its mistakes. This is, in effect, the condition that Goldman (2001, pp. 99--101) lays down for a concurring opinion to carry additional weight: the second party must be more likely to concur when the first is right than when the first is wrong, and must not be what he calls a `non-discriminating reflector' of the first.

One consequence is that it is not enough for a reviewer to catch many mistakes, if its approval is to be informative. A reviewing agent could challenge many incorrect results, yet if it also frequently challenges correct results, its eventual approval may be less informative than the number of mistakes it catches would suggest. Nor does disagreement between A and B necessarily mean that B has identified an error, since B may simply have produced a different incorrect answer (if the correct answer is 6 and A answers 3, B may have answered 7). What gives B's agreement its evidential value is thus the difference between how B responds to A's correct answers and how it responds to A's mistakes.

In actual multi-agent workflows, agents often perform different kinds of work, but the same question arises. When a reviewing agent approves code written by a coding agent, it endorses the claim that the code meets its requirements, and that approval is informative only if the reviewer is more likely to approve code that meets the requirements than code that violates them. The two-agent model does not describe every aspect of a multi-agent workflow, but it does isolate what makes agreement informative. Whether a review also improves the work is a separate question.

\subsection*{4.2 When agreement is informative}

With this model in hand, we can ask what agreement between two agents tells us in different circumstances. We begin with a case in which agreement can be counted on, on average, as evidence of correctness. Take two agents that are equally accurate, each answering more than half of the questions correctly. As long as they do not agree on every question, their agreement increases the probability that their shared answer is correct, compared with relying on either agent alone.

\textbf{Proposition 1 (symmetric reassurance).} If \(p_{A} = p_{B} = p > 1/2\) and \(a < 1\), then agreement corroborates:

\(\frac{c}{a} > p.\)

\emph{Proof in Appendix A.}

Proposition 1 does not require agents to arrive at their conclusions independently: its result holds even if they share information or influence each other, provided the stated conditions are satisfied. The result is, however, an average across the full set of questions used to evaluate the agents, and it does not entail that their agreement is equally informative in every particular case. The agents might, for example, be especially prone to making the same mistake on certain kinds of questions (those with a tempting but wrong answer, for instance, or those that turn on an exception to a general rule), and agreement on those questions may provide little reason for greater confidence. This qualification becomes important in Section 4.5.

\subsection*{4.3 Identical accuracy and agreement, different inferences}

Proposition 1 dealt with two agents that answer correctly equally often. In practice, however, multi-agent systems often involve agents that differ in accuracy, including cases in which a less accurate agent is assigned to review the work of a more accurate one (Kenton et al., 2024; Khan et al., 2024; Greenblatt et al., 2024). Suppose, then, that A is more accurate than B (p\textsubscript{A} \textgreater{} p\textsubscript{B}). Even if we know how frequently each agent answers correctly and how often the two agree, those figures do not tell us how much of their agreement falls on questions where both agents are correct.

What matters here is c, the probability that both agents are correct. The agents' accuracy and agreement rates confine c to a certain range but do not fix its value (Appendix A gives the exact bounds). Within that range there is a tipping point. As we saw in Section 4.1, agreement adds no further evidence when c/a = p\textsubscript{A}, that is, when c = a\ensuremath{\cdot}p\textsubscript{A}. If c lies above this value, agreement supports A's answer, and if c lies below it, agreement counts against it.

\textbf{Proposition 2 (underdetermination)}. If a\ensuremath{\cdot}p\textsubscript{A} falls strictly within the range of values that c can take, the same individual accuracy rates and overall agreement rate are compatible with three different scenarios. Depending on how the five possible outcomes are distributed, agreement may (i) increase confidence in A's answer, when c \textgreater{} a\ensuremath{\cdot}p\textsubscript{A}; (ii) leave confidence unchanged, when c = a\ensuremath{\cdot}p\textsubscript{A}; or (iii) reduce confidence, when c \textless{} a\ensuremath{\cdot}p\textsubscript{A}.

In other words, knowing how accurate the two agents are and how frequently they agree may still not be enough to tell us whether their agreement provides additional evidence of correctness.

Table 1 illustrates the three scenarios with a simple example. Suppose agent A answers 90\% of questions correctly, agent B answers 55\% correctly, and the two agents agree on 60\% of questions. With these three figures held fixed, the probability that both agents are correct can still lie anywhere between 0.525 and 0.55, and the tipping point of 0.54 falls inside this range. The three cases differ in the value of \emph{c} and in the corresponding distribution of the other outcomes. Despite identical individual accuracy and overall agreement rates, agreement is a reason for reduced confidence in the first, uninformative in the second, and reassuring in the third.

\textbf{Table 1.} Three possible distributions of the five outcomes, each with the same individual accuracy rates (p\textsubscript{A} = 0.90; p\textsubscript{B} = 0.55) and the same overall agreement rate (a = 0.60). Agreement is assessed against A's individual accuracy of 0.90.

\begin{center}
\begingroup\fontsize{8.1}{9.7}\selectfont
\setlength{\tabcolsep}{3pt}\renewcommand{\arraystretch}{1.28}
\begin{tabular}{@{}lrrrrr>{\centering\arraybackslash}p{65pt}>{\centering\arraybackslash}p{77pt}>{\raggedright\arraybackslash}p{63pt}@{}}
\toprule
Case & $c$ & $s$ & $d$ & $x$ & $y$ & \shortstack{P(correct $\mid$\\ agree)} & \shortstack{P(A correct $\mid$\\ disagree)} & \shortstack{Agreement\\ is} \\
\midrule
I & 0.525 & 0.075 & 0.000 & 0.375 & 0.025 & 0.875 & 0.938 & disconfirming \\
II & 0.540 & 0.060 & 0.030 & 0.360 & 0.010 & 0.900 & 0.900 & neutral \\
III & 0.550 & 0.050 & 0.050 & 0.350 & 0.000 & 0.917 & 0.875 & corroborating \\
\bottomrule
\end{tabular}
\endgroup
\end{center}

In case I, B agrees with A on 75\% of A's errors but on only about 58\% of A's correct answers, so B's agreement should lower confidence in A's answer. Case III reverses this relationship. The three cases differ in what B's agreement actually tracks, and not in how often it occurs.

This finding is particularly relevant when a less capable, or less computationally expensive, agent reviews the work of a stronger one. Such a reviewer may be less accurate overall, and yet its approval could still provide useful evidence that the stronger agent's work is correct. Whether it does cannot be read off the agents' individual accuracy and agreement rates. Hence the need for a different kind of evidence: cases with independently known correct answers, or targeted tests that show how the reviewer responds to faults in the work it assesses.

One qualification should be added here. The example depends on questions that have more than one wrong answer. When a question has only two possible answers, two agents that are both wrong must give the same wrong answer, and in that case the agents' accuracy rates and agreement rate do settle the overall evidential value of their agreement. As the next subsection shows, however, even then they do not settle what agreement on a particular answer is worth.

\subsection*{4.4 Endorsement of a particular result}

So far, `agreement' has meant only that two agents gave the same answer, whichever answer it happened to be. Often, though, which answer it was is exactly what matters. Take two agents that each read a medical scan and are required to give one of two answers, `tumour' or `clear'. They can agree in two ways, and the two need not be equally trustworthy. Suppose both agents share the same weakness, a tendency to mistake a harmless cyst for a tumour. Whenever a scan shows such a cyst, both will say `tumour', and both will be wrong. Their agreement on `tumour' is then often mistaken, while their agreement on `clear' remains nearly always right. A doctor who is told that both agents found a tumour therefore needs to know how much their agreement on `tumour' is worth, which may be very different from the value their agreement has in general. As the next proposition shows, this more specific question can remain open even when a great deal is known about the two agents.

\textbf{Proposition 3 (result-specific underdetermination)}. Let two agents each answer yes or no. Each agent's rates of correct `yes' and correct `no' answers, together with the frequency of every combination of their responses, do not in general determine the evidential value of their agreement on a particular answer: that agreement may increase, leave unchanged, or reduce the probability that the shared answer is correct.

What is missing, in the scan example, is how often the two agents' `tumour' verdicts coincide when a tumour is really there, as against when both have made the same mistake. Appendix A proves Proposition 3 by constructing cases in which all of these quantities are held fixed, while the evidential value of the agents' agreement on `yes' ranges from negative to positive.

This finding matters most when one agent's approval is used to authorise another agent's work. Those who run such a system may have extensive records of how often its agents approve or reject outcomes, and of how frequently their assessments agree. But unless those records also show which assessments were correct, a workflow can produce perfectly consistent patterns of approval while no one is in a position to say what value those approvals have.

\subsection*{4.5 Agreement across different kinds of tasks}

The preceding subsections treated the questions put to the agents as a single pool. But agreement that provides strong evidence of correctness on one kind of task may offer little reassurance on another, even when the same agents are involved. Suppose two agents answer a collection of questions about a retailer's refund policy, of which 80\% are routine, such as identifying the return period or determining which specific documents the policy accepts. On questions of this type, each agent answers correctly 95\% of the time, and when the agents do make mistakes, their incorrect answers usually differ. If the policy allows returns within 30 days, for example, one agent might wrongly report a 14-day period while the other reports 60 days, so that both are wrong but they do not agree.

The remaining 20\% of questions involve provisions that invite a plausible but mistaken reading. Suppose, for example, that the policy accepts receipts issued either by the retailer or by an approved third-party seller. Both agents might nevertheless assume that only retailer-issued receipts qualify, and then wrongly reject a valid return. The mistake is tempting because it follows a familiar assumption about retail returns (namely, that a shop will refund a purchase only on its own receipt), even though it contradicts the actual policy of this retailer. On these harder questions, each agent is correct only 30\% of the time, and the agents often choose the same wrong answer. We call the routine questions class E (easy) and those that invite a common misreading class L (lure).

\textbf{Table 2.} Reference-class reversal in the evidential value of agreement. The pooled row combines classes E and L in an 80:20 ratio.

\begin{center}
\begingroup\fontsize{8.3}{10}\selectfont
\setlength{\tabcolsep}{3pt}\renewcommand{\arraystretch}{1.3}
\begin{tabular}{@{}lrrrrr>{\centering\arraybackslash}p{72pt}>{\raggedright\arraybackslash}p{67pt}@{}}
\toprule
Class & \shortstack{Share of\\ tasks} & \shortstack{Accuracy\\ (each agent)} & $c$ & $s$ & \shortstack{P(correct $\mid$\\ agree)} & \shortstack{P(A correct $\mid$\\ disagree)} & \shortstack{Agreement\\ is} \\
\midrule
E (routine) & 0.80 & 0.95 & 0.9025 & 0.0005 & 0.999 & 0.490 & corroborating \\
L (lure) & 0.20 & 0.30 & 0.2000 & 0.6000 & 0.250 & 0.500 & disconfirming \\
Pooled & 1.00 & 0.82 & 0.7620 & 0.1204 & 0.864 & 0.493 & corroborating \\
\bottomrule
\end{tabular}
\endgroup
\end{center}

\emph{Note.} The remaining outcomes are \emph{x} = \emph{y} = 0.0475 and \emph{d} = 0.002 in E, and \emph{x} = \emph{y} = 0.1000 and \emph{d} = 0 in L, where \emph{x} and \emph{y} are the probabilities that only A or only B is correct, and \emph{d} is the probability that both are wrong with different answers. The probabilities for E and L are calculated within each class; pooled values are weighted averages across classes.

On the difficult L tasks, agreement actually reduces the likelihood of correctness, as the second row of Table 2 shows. The agents agree on 80\% of these tasks: on 20\% both are correct (c), and on 60\% both give the same wrong answer (s). An agreed answer is therefore right only one time in four (0.20/0.80 = 0.25), which is lower than each agent's accuracy of 30\% on these tasks. Disagreement, by contrast, is a more encouraging signal. The agents disagree on the remaining 20\% of L tasks, and, as the note to the table indicates, on each of these exactly one agent is right: A alone on 10\% and B alone on 10\%, with no cases in which both are wrong in different ways. When the agents disagree, the probability that A is correct therefore rises to 50\% (0.10/0.20).

Yet the pooled numbers tell a different story. Across all tasks, agreement increases the probability of correctness from 82\% to roughly 86\%. An evaluation based only on pooled results would therefore encourage greater confidence in an agent's endorsement precisely where that endorsement offers less reason to trust the result.

\textbf{Proposition 4 (reference-class reversal).} Agreement can corroborate in the aggregate while disconfirming within a particular class of tasks, and the aggregate statistics give no indication of this.

This pattern is closely related to Simpson's paradox (Simpson, 1951), in which an association that appears in aggregated data fails to hold, or is even reversed, within the groups that make up the data. What agreement tells us depends on the class of tasks under consideration. For a particular output, evidence drawn from sufficiently similar tasks may be more informative than a broad average. Section 6 returns to the limits of such generalisation.

\subsection*{4.6 Shared information and deference}

The analysis so far has taken the agents' answers as given. In actual workflows, however, agents often exchange information and influence one another before reaching their conclusions. Suppose several agents are asked to assess a company's financial position. They may all rely on an earlier summary that omits a significant liability, which leads them to endorse the same mistaken assessment. Alternatively, one agent might go back to the original financial filings, discover the omission, and prompt the others to revise their conclusions.

In both cases, interaction makes the agents' judgments dependent on one another, but dependence does not, by itself, settle the evidential value of their agreement. That depends on what the person relying on the assessment already knows, and on whether the additional assessment gives them information that helps to tell correct work from work containing errors. An agent that merely repeats an earlier interpretation may contribute little new evidence, whereas one that checks the interpretation against information that had not previously been examined may provide stronger grounds for confidence.

\textbf{Proposition 5 (screening off).} Let \(W\) indicate whether the result being assessed is correct, whether that result is an answer to a question, a decision, or some other output. Let \(Y_{1}\) and \(Y_{2}\) represent the agents' outputs, and \(U\) the relevant shared information already known to the person evaluating the result. If \(Y_{2}\) is conditionally independent of \(W\) given \(Y_{1}\) and \(U\), then:

\(P\left( W = 1 \mid Y_{1},Y_{2},U \right) = P\left( W = 1 \mid Y_{1},U \right),\)

for events of positive probability, where \(W = 1\) means that the result is correct. Put simply, if the second agent's response tells us nothing about correctness beyond what we already know from the first agent's response and from the information the agents share, then learning that the second agent agrees cannot increase our confidence in the result.

This is a version of the problem of dependent testimony (Goldman, 2001), which also arises in accounts of correlated votes (Dietrich \& Spiekermann, 2013). When two people make the same claim, their agreement may look like two separate pieces of evidence, but if both are merely repeating what they heard from the same original source, the second adds little to the first. Bara (2026) states an equivalent result in information-theoretic terms, calling a report that adds no information beyond those already received an `epistemic Sybil', and finds in experiments with LLM agents that treating such reports as independent produces marked overconfidence.

The information represented by \(U\) matters because the evidential value of an endorsement depends partly on what the observer already knows. If the person relying on two agents' assessments of a financial filing has seen only the first agent's summary, the second agent may tell them something new from the filing. If the second agent merely repeats the first agent's interpretation, its endorsement may contribute no additional evidence. This is why we need to establish the provenance of an endorsement, that is, what the agent that issued it actually examined and where its information came from, and why we should not simply assume that shared information or a common model makes agreement uninformative. Methods for recording provenance in agentic workflows are now an active area of research (Souza et al., 2025; Wang et al., 2026).

In practice, dependence between agents is rarely complete. An agent may sometimes adopt another agent's answer and sometimes reach its own conclusion, and its tendency to adopt an earlier answer may differ depending on whether that answer is correct. Appendix A gives a simple model of this. If B is equally likely to adopt A's answer whether A is right or wrong, then the more B defers, the less its agreement tells us about whether A is correct, because a growing share of its endorsements reflects the adoption of A's answer and not B's own assessment. If B is more likely to adopt A's answer when A is wrong than when A is correct, its agreement can actually count as evidence against that answer. Whether an opinion that depends on another can add support at all is disputed in the epistemology of disagreement (Goldman, 2001; Lackey, 2013). On the model given here, the answer turns on the form that the dependence takes.

These possibilities also show why agreement rates measured before agents interact cannot simply be used to assess the value of their agreement after they have exchanged information or revised their conclusions. Empirical findings on mistaken peer influence and sycophancy give us good reason to examine these relationships in practice (Wynn et al., 2025; Ha \& Mitchell, 2026; Sharma et al., 2024; Yao et al., 2025).

This analysis should be distinguished from the measure of shared error used by Kim et al. (2025), which asks how often two models give the same wrong answer among the cases in which both are wrong (in the terms of Section 4.1, \emph{s}/(\emph{s}+\emph{d})). The likelihood ratio for endorsement asks a different question, namely how much more likely an agent is to agree when the result being endorsed is correct than when it is wrong. A high rate of agreement on wrong answers may indicate a shared vulnerability, but establishing the evidential value of an endorsement also requires knowing how agreement relates to correct results.

Kim et al.'s findings therefore complement the propositions developed in this section without proving them. Their empirical work measures patterns of correlated errors under particular task distributions, whereas our propositions establish what can be inferred about the evidential value of agreement from different kinds of information, and where those inferences run out. Neither implies that all agreement between LLM agents is uninformative, and in the cases covered by Proposition 1, agreement supports correctness on average.

\subsection*{4.7 What the formal results establish}

Taken together, the formal results show what can, and cannot, be inferred about the evidential value of agreement between AI agents. An additional endorsement provides evidence of correctness when it helps to tell correct results from incorrect ones, given what the person relying on the result already knows. Proposition 1 shows that individual accuracy and agreement rates can sometimes support a positive inference, without assuming the agents reached their judgments independently. Propositions 2--5 show why those rates can also leave the value of an endorsement unresolved, depending on the result being assessed, the class of tasks, and what the observer already knows. An endorsement that is reassuring across a broad collection of tasks may provide little evidence, or even evidence against correctness, within a particular group of tasks.

The account draws on probabilistic theories of evidence and on the epistemology of testimony, where dependence among informants affects the weight of multiple reports (Goldman, 2001; Bovens \& Hartmann, 2003; Lackey, 2013; Dietrich \& Spiekermann, 2013). It does not require agents to possess beliefs, nor does it require an agent to detect every error for its agreement to be informative.

An approval may reflect a check against a specification, new evidence, or a previously unexamined test. It may equally inherit an assumption from an earlier stage. The existence of another agent, including one assigned to review, does not establish which has happened. Where approval is offered as evidence of correctness, its contribution must be evaluated against appropriate cases or independently checkable requirements, rather than inferred from the workflow's organisation. Section 5 turns to how interaction changes the results themselves.

\section*{5. Shared Context, Error Correction, and the Cost of Convergence}

\subsection*{5.1 Productive exchange and common vulnerability}

Information-sharing can help agents coordinate and correct mistakes, but it can also pass errors forward and make later endorsements less informative. These effects need not trade off. A policy clause retrieved by one agent can both help in the repair of a faulty piece of code created by another agent and provide a third agent with the evidence it needs for an informative test. The important question is how particular exchanges affect the correctness of the work, and what additional evidence subsequent endorsements provide.

In the refund-policy case, what decides whether a critic agent catches the omitted clause is the information available to it: whether it can examine the original policy for itself, or has to rely on the coding agent's account of it. Even a capable reviewer can be led astray when a disputed requirement has already been presented to it as settled.

Experimental studies of multi-agent debate and self-correction indicate that interactions between agents can lead to useful corrections, but that they can also introduce mistakes, encourage deference, or cause agents to converge on an incorrect result (Choi et al., 2025; Huang et al., 2024; Ha \& Mitchell, 2026). Showing that interaction improves the work therefore means examining what actually changes: whether errors are detected and corrected, whether what was already correct is preserved, and whether new mistakes are introduced. Both correction and corroboration have to be evaluated after the agents have interacted, because the patterns of accuracy and agreement observed beforehand may no longer describe their subsequent judgments.

\subsection*{5.2 Repairs, corruptions, and attribution}

We now turn to the question of whether interaction between agents actually improves the work itself. One agent may challenge another's work by supplying a missing source, pointing out a contradiction, or showing that an implementation fails to meet a specified requirement. Such criticism does not necessarily produce improvement, and a revision prompted by an objection may even replace a correct result with an incorrect one.

Whether an exchange leads to improvement depends partly on what the agents can check their work against. Running code, checking a proposed schedule against its constraints, or going back to an original document can reveal errors that further discussion of an existing explanation might leave undetected. Research on self-correction in the absence of reliable external feedback gives us reason to be cautious about expecting repeated criticism, by itself, to improve results (Huang et al., 2024; Kamoi et al., 2024). An agent that accepts a persuasive but mistaken explanation may build its criticism around the same error, or persuade other agents to revise work that was already correct.

Software testing offers a well-known version of the same difficulty. The test-oracle problem concerns how to establish the intended behaviour against which a program should be checked. Tests generated from defective code may mistake its behaviour for the requirement and reproduce the fault (Barr et al., 2015; Konstantinou et al., 2024). Descriptions written in the style of a specification can help tests to expose bugs (Zhao et al., 2026), although a specification generated by an LLM may itself reproduce the mistaken interpretation underlying the code.

One way to evaluate the effects of interaction is to look at how correctness changes between the initial result and the revised one. A repair turns a wrong result into a correct one, and a corruption turns a correct result into a wrong one. Let \(R\) be the probability of repair and \(H\) the probability of corruption, measured over the evaluation tasks. Provided that correctness means the same thing before and after revision, the change in accuracy is simply the difference between the two:

\[
\begin{aligned}
\text{Change in accuracy} & = P(\text{initially wrong, finally correct}) \\
&\quad - P(\text{initially correct, finally wrong})=R-H.
\end{aligned}
\]

Simple as it is, this identity brings out something that a final score conceals, which is that two workflows can reach the same accuracy through very different patterns of helpful and harmful revisions. Starting from 80\% correct answers, for example, a process that repairs 15\% of all cases but corrupts 5\% finishes at 90\%, and so does a process that repairs 10\% and corrupts none. The first, however, also damages results that were correct to begin with, and a process that frequently overturns correct results may be a risky form of oversight. Repairs and corruptions should accordingly be reported separately, including across classes of tasks where the balance between them may change.

These measurements tell us what changed during a workflow, but not necessarily what caused the change. A collaborative workflow may perform better because it uses more computation, more tools, or more attempts, and not because agents exchange information or revise one another's work. To isolate the contribution of interaction, we need to compare the collaborative workflow with an appropriate alternative, evaluated on the same tasks and with comparable resources: a set of independent answers combined without discussion, a single agent given a similar computational budget, or a simpler pipeline that keeps the specialist checks but removes the back-and-forth between agents. The resulting difference in performance can be written as:

\[
\text{Interaction advantage} = P(\text{correct}\mid\text{collaborative workflow}) \\
- P(\text{correct}\mid\text{matched alternative}).
\]

This difference should be read as evidence of a causal benefit only when the design of the evaluation supports that conclusion. Random assignment or carefully matched ablations, in which one step of the workflow is removed at a time, can help to rule out competing explanations. An expensive team of agents outperforming a cheaper single-agent run cannot, by itself, show that interaction was responsible (Choi et al., 2025; Cemri et al., 2025).

Taken together, these points suggest a practical approach to evaluating multi-agent workflows. On a specified class of tasks, a coordinated workflow is compared with a matched alternative. The evaluation should record which errors originate in the initial work, which appear during handoffs, which are detected, which are actually corrected, and which revisions introduce new mistakes. It should also preserve the requirements or evidence used in checking the work, and identify the defects that the checks were unable to detect. A design of this kind will not reveal every hidden cause of failure, and some tasks resist clear right-or-wrong labels. It does, however, tie claims about the benefits of collaboration to observable changes in correctness and to the processes responsible for them.

\subsection*{5.3 The tension between correction and corroboration}

We are now in a position to return to the tension noted in Section 3.2. A successful interaction can improve a result without providing additional evidence of its correctness. A reviewer may have repaired a mistake by applying a test, but if the person relying on the result has already seen the test and its outcome, a later approval that merely reports the same finding adds no further evidence. Likewise, a critic may draw on another agent's explanation to spot an inconsistency and help correct it, even if its final agreement provides little additional evidence.

This tension can be eased by having the reviewing agent first assess the work against the original requirements, without seeing the producer's reasoning, and record its verdict. Only then is it shown that reasoning and allowed to discuss the work with the producer. Because the first verdict is formed before the producer's explanation is shown, one potential source of influence is reduced. That does not, however, establish that the initial verdict is informative: its evidential value still depends on how reliably the review distinguishes correct work from faulty work. Subsequent discussion may then help repair errors identified in the first assessment. The separation does not remove vulnerabilities the agents already share, including those arising from a common underlying model. It simply limits the influence of the producer's explanation on the initial assessment. Whether this arrangement works better for a given task than giving agents early access to the same specification or executable test is an empirical matter. The two contributions may coincide, but each has to be established on its own terms.

\section*{6. Common Failure and Coverage}

The preceding sections examined when agreement between agents provides evidence of correctness, and whether their interactions actually improve the results they produce. Establishing either contribution under one set of conditions, however, does not tell us how reliably it will hold under others. This section first considers why agents may make the same mistakes even without directly influencing one another, and then examines how differences between classes of tasks limit the extent to which evidence of collective reliability can be generalised.

\subsection*{6.1 Common failures despite independent development}

The possibility that separately developed systems may fail together has an important precedent in software engineering. Under N-version programming, different teams implement the same software specification, and each of the resulting versions is run on the same inputs (Avizienis, 1985). The expectation is that one version may succeed where another fails, which would reduce the likelihood of a collective failure. When Knight and Leveson (1986) tested 27 independently developed programs on a million inputs, however, they found that the programs' failures coincided more often than independence would predict. Independent construction, in other words, had not produced independent failure.

Eckhardt and Lee (1985) provided a formal explanation for this phenomenon. Some inputs are harder to handle correctly than others, and whenever the probability of failure differs from one input to another, two independently developed versions will both fail more often than their average failure rates would suggest, simply because they run into the same harder inputs. To reduce the risk of such common failures, Littlewood and Miller (1989) proposed \emph{forced diversity}, which involves combining methods with different strengths and weaknesses, so that an input that is hard for one version may be easier for another.

The same relationship between task difficulty and shared failure applies to LLM-based multi-agent systems, as the hospital-scheduling example in Section 2.1 was meant to illustrate. The original studies concerned programs whose behaviour was generally deterministic for a given input, whereas LLMs introduce additional sources of variation, including differences across model configurations, prompts, and repeated responses. Yet even agents that operate separately, use different models, and do not exchange information may struggle with the same difficult tasks. And when agents also share model architectures, information sources, or earlier interpretations of a task, there are further opportunities for errors to coincide or to propagate. How frequently such failures occur, and whether subsequent interaction helps to detect them, has to be established empirically.

Within a single workflow, these shared difficulties can combine with the intra-workflow monoculture described in Section 2.2. A mistaken interpretation may pass from a planner agent to a specialist agent and then to an evaluator agent, producing several apparent endorsements of the same result without any additional opportunity to discover the underlying error.

\subsection*{6.2 Performance across task classes}

Section 4.5 showed how agreement can be reassuring overall yet misleading on a particular type of question. Here we examine whether the collaborative workflow itself performs better than an alternative across the tasks for which it will be used. A gain measured across a pool of evaluation tasks is an average over that particular mix of tasks, and it need not remain positive when the mix changes.

Consider a workflow that is 10 percentage points more accurate than a matched alternative on routine tasks, but 25 points less accurate on difficult ones. If 90\% of the evaluation tasks are routine, collaboration improves average accuracy by 6.5 points, despite its substantial disadvantage on the difficult cases. If the proportion of difficult tasks rises to 30\%, however, the same workflow performs 0.5 percentage points worse overall than the alternative. The break-even point comes when routine tasks make up about 71\% of the mix. Nothing has changed in the relative performance of the two workflows within either class of tasks. All that has changed is the proportion of routine and difficult tasks included in the evaluation.

Aggregate evaluation remains informative. What the arithmetic brings out is that claims about reliability hold only for the range of tasks on which they were established. This applies to agent endorsement as much as to agent correction. A reviewing agent that tells right from wrong on routine work may still approve systematic errors on unfamiliar tasks. Statements about a multi-agent system's reliability should therefore make clear which classes of tasks they rest on, and those who rely on them should check that the situations in which the system will be used fall within those classes.

We call this range the \emph{coverage} of the evidence: the tasks and conditions over which it gives us reason to expect that collaboration will correct errors or corroborate results. Coverage describes how far the evidence for either contribution can reasonably be extended, and so it sets a limit on both of them and is not a third contribution alongside them.

There is no universal level of task similarity that settles this question. A valid assessment has to make its standards of success explicit, and has to consider whether the tasks evaluated adequately represent the difficulties and sources of error likely to arise in the intended setting. An evaluation may justify reliance on a narrow class of tasks while leaving more ambitious claims about general reliability unsupported.

Existing findings about model diversity and correlated errors must be read with the same care. Correlated errors on multiple-choice questions do not tell us how agents behave when writing code, revising plans, or verifying factual claims with external tools, and a correlation among high-performing models does not imply that every agentic system becomes less reliable as model capability increases. Testing these possibilities requires studies that vary the kinds of task, the patterns of interaction between agents, the amount of context they share, and the pairing of models, recording both the errors that coincide before interaction and the failures that persist after review. The broader lesson is that evidence of collective reliability is always evidence about particular tasks and conditions. A multi-agent system warrants a broader claim of reliability only to the extent that its evaluation supports that broader use.

\section*{7. Vouching, Authorisation, and Warranted Reliance}

\subsection*{7.1 When one agent vouches for another}

Nominal independence becomes consequential when one agent's assessment authorises another's work. An LLM judge may label answers when independent ground truth is unavailable. A coding agent's approval may permit deployment, and a research agent's citation check may turn a draft into a report presented as verified. In each setting, endorsement changes what a person or organisation is prepared to accept or authorise.

Kim et al. (2025) provide direct evidence of the first of these risks. Using an LLM as a stand-in for ground-truth labels, they find that judges can inflate the measured accuracy of models that are less accurate than the judge, because wrong answers that the judge shares with the model are counted as correct, and the inflation can be pronounced among models from the same provider or architecture. Their result concerns the evaluation of model responses against benchmark data and not approvals in a multi-stage deployment, but it shows how agreement between producer and evaluator can pass for evidence of correctness when their errors coincide.

None of this requires an approving agent to be perfectly accurate, or to be built on an independent model. What it needs is a demonstrated ability to tell sound work from work containing the relevant errors, over and above what the decision-maker already knows. That ability might be shown through tests run against an independently specified requirement, a comparison with validated records, or labelled measurements of how often the judge wrongly approves work containing plausible faults. A review that repeats the producer's own account can be useful for editing while adding no reason to accept the substantive claim.

\subsection*{7.2 Evidence adequate to the reason offered for trust}

Reliance on a multi-agent system raises two questions: does it produce reliable results under specified conditions, and what does the available evidence justify someone in trusting it to do? A system may be reliable in practice even when its reliability has not yet been established by testing. Conversely, performing better than a single-agent system does not necessarily make it reliable enough when mistakes have serious consequences. Before an approval can justify action, we need both a defensible starting assessment of correctness and evidence of how approval responds to errors on comparable tasks.

A simple calculation then illustrates how these considerations interact with the stakes. Let \(q\) be the probability, justified by the available evidence, that the proposed result is correct at the time of the decision, (G) the gain from acting on a correct result, and \(L\) the loss from acting on an incorrect one, each relative to not acting. Acting has expected advantage \(qG-(1-q)L\), which is positive when \(q>L/(G+L)\).

An approval updates the probability of correctness prior to approval through the likelihood ratio introduced in Section 4.1: how much more likely approval is for correct work than for faulty work, given the relevant information already available to the decision-maker. If the ratio has been established for the task at hand and that informational baseline, approval multiplies the initial odds of correctness by the ratio. For illustration, if the justified starting probability of correctness is 90\%, the corresponding odds are 9 to 1. An approval from a reviewer with a ratio of 9 raises them to 81 to 1, a probability of about 0.99, whereas one from a reviewer with a ratio of 1.1 raises them only to about 10 to 1, or 0.91.

Whether an approval is enough to justify acting therefore depends on how much additional evidence it provides for the particular kind of work being assessed, and on the consequences of making a mistake. This is not a universal threshold: reversible advice and irreversible deployment warrant different standards of reliance.

Table 3 distinguishes four kinds of claim commonly offered as reasons for relying on a multi-agent system. The evidence in each row becomes necessary only when the corresponding claim is used to justify a decision. A workflow's favourable final score, for instance, supports the first claim, and does not by itself license the inference that its own approvals amount to independent confirmation. Coverage, the fourth row, is a condition on applying the other three claims: even strong evidence of overall performance, correction, or corroboration justifies reliance only across tasks and conditions adequately represented in the evaluation.

\Needspace{390pt}
\textbf{Table 3.} Four claims that may be offered as reasons for relying on a multi-agent system, with the evidence each requires.

\begin{center}
\begingroup\fontsize{8.65}{10.6}\selectfont\renewcommand{\arraystretch}{1.18}\setlength{\tabcolsep}{4pt}
\begin{tabularx}{\textwidth}{@{}>{\RaggedRight\arraybackslash}p{.195\textwidth}>{\RaggedRight\arraybackslash}p{.242\textwidth}>{\RaggedRight\arraybackslash}p{.263\textwidth}>{\RaggedRight\arraybackslash}X@{}}
\toprule
\textbf{Claim offered as the reason for reliance} & \textbf{Evidence that supports it} & \textbf{How it can be obtained} & \textbf{What it does not show} \\
\midrule
The system as a whole produces reliable results & Accuracy of the final results on tasks representative of actual use & Run the whole workflow on tasks whose correct results have been established independently & That any approval inside the workflow is independent confirmation, or that the multi-agent arrangement is the reason for the result \\
\addlinespace[3pt]\midrule
The reviewing stage is a safeguard (corroboration) & How often the reviewer approves correct work and how often it approves faulty work, for each kind of error & Give the reviewer correct work alongside work containing known, planted errors & That review improves the work, or that the reviewer catches kinds of error that were not tested \\
\addlinespace[3pt]\midrule
Interaction between agents improves results (correction) & Repairs and corruptions, reported separately, and the difference from a matched alternative & Compare first drafts with final results, and run a single agent or a simpler pipeline with the same resources on the same tasks & That the approvals reached after interaction are informative \\
\addlinespace[3pt]\midrule
The evidence applies to the intended use (coverage) & The measures above broken down by class of task, and the mix of classes expected in use & Sort the evaluation tasks into classes, and compare their mix with the tasks the system will actually face & Anything about classes of task that were not evaluated \\
\bottomrule
\end{tabularx}
\endgroup
\end{center}

An organisation deciding whether to let an agentic system update its refund-policy software without human approval can use the table by asking which of these claims its case for adoption actually rests on.

This is the constructive side of the distinction between having a role and performing a function. A collective check earns authority when there is reason to think that its outputs respond to error in the relevant way. An internal test can meet that standard, and a system that is reliable end to end may justify bounded use even when no particular approval within it carries independent evidential force. Our account asks only that a claim about collective reliability be supported by evidence suited to that claim, and that reliance not extend beyond the conditions the evidence supports.

Epistemic authority here does not mean that a system possesses knowledge, that its verdicts must be accepted, or that those deploying it can transfer responsibility for their decisions to it. It means that its results and procedures can provide defensible grounds for accepting an output or authorising an action, and those grounds can be revised when failures emerge, tasks change, or shared errors become apparent.

It would be too strong to insist that no agentic system may rely on its internal checks. Software can run self-tests that reveal real defects, and a reviewer using the same model may identify an error that was missed on the first pass. Our conclusion is narrower: internal agreement cannot, by itself, validate the reliability of the procedure that produced it, and the grounds of reliance should not shift silently from a claim about end-to-end performance to a claim about the authority of an approving stage.

Reliable internal checking and accountability are compatible, in that an organisation can delegate work to agents while remaining responsible for understanding the grounds on which their outputs are accepted.

\subsection*{7.3 Oversight as a system of fallible checks}

These distinctions carry particular weight in AI oversight. A model may judge the output of another model, weaker models may help to supervise stronger ones, and monitoring agents may flag unsafe actions before they are executed (Irving et al., 2018; Bowman et al., 2022; Khan et al., 2024; Kenton et al., 2024; Zheng et al., 2023; Greenblatt et al., 2024). In such settings, review may become the basis on which an output is accepted, a system proceeds, or a human gives up further scrutiny, and the risk is that the authority accorded to a check may exceed what its actual ability to catch the relevant failures warrants.

A useful monitoring agent is one that responds to the faults it is appointed to detect. If a monitor supplies a new test result, the test may justify both a correction and additional confidence. If it copies the producer agent's interpretation of the task, its approval may add nothing. The apparent institutional separation of producer and overseer does not tell us which of these is happening.

Empirical work on shared model failures and on evaluators' preference for their own outputs gives us reason to examine such relationships directly (Panickssery et al., 2024; Goel et al., 2025). In adversarial settings, the monitor must also be assessed against attempts to exploit its weaknesses (Motwani et al., 2024; Hammond et al., 2025; Greenblatt et al., 2024). A credible case for oversight requires evidence about which defects the monitor detects and which it misses, about the effect of its interventions, and about the tasks over which these findings hold. Where a check cannot resolve an objection, escalating to further evidence or to human review may be more defensible than forcing an approval.

As agents divide the work of writing, testing, approving, and executing decisions, responsibility can become difficult to locate. The difficulty resembles the `many hands' problem in organisational accountability (Thompson, 1980; Nissenbaum, 1996). A log stating that an approval occurred identifies a stage of the workflow, but it does not show which errors were examined, or whether a warning would have altered the final decision. For the same reason, a check should examine what an agent actually did, such as the tool calls it made and the sources it retrieved, and should not rest on the agent's own summary of its work. Organisations that deploy such systems must therefore preserve the evidence on which checks were based, and ensure that the findings of those checks are able to affect what happens next. A formal division of roles cannot replace responsibility for the system's behaviour, particularly when an approval authorises actions that are difficult to reverse.

For those who design multi-agent workflows, the implication is that approval procedures should be evaluated as instruments for detecting errors, and not as formal roles. In practice, a workflow can preserve independent task specifications, record the provenance of retrieved evidence, that is, where it came from (Souza et al., 2025), use executable checks where appropriate, and record unresolved objections instead of converting every exchange into consensus. It can also keep testing its reviewing agents once they are deployed, by routinely including work with known, planted errors among the work they are asked to review. This gives a running measure, for each kind of task, of how reliably a reviewer catches faults, and it shows when that reliability changes as the tasks change. Each of these design choices is a hypothesis about reliability, whose merit has to be shown by testing and cannot be inferred from its name. Proposals to separate review into distinct functions, such as Kao's (2026) producer, challenger, evidence checker, and acceptance owner, should be read in the same way.

A final approval has authority only to the extent warranted by the evidence supporting the check that produced it. Where multiple stages share a mistaken premise, authority does not grow simply because the premise has been repeated. Where an agent exposes a defect that was missed earlier, or supplies new evidence against a relevant failure, collaboration can earn greater reliance. This is the central constructive claim of the error-relative account.

\section*{8. Objections and Implications}

It may be objected that human teams, too, are only nominally independent, since shared training, professional conventions, institutional incentives, and common evidence can lead experts to repeat one another's mistakes. We agree. Our point is that a human-style division of labour cannot serve as a default justification for reliability in an architecture where roles may be differentiated by instruction alone. The account applies wherever roles are separated more readily than vulnerabilities, and LLM workflows make that gap unusually easy to reproduce at scale.

A second objection is that our account undervalues a strong system-level benchmark. If an entire pipeline is reliable on representative tasks, why should it matter whether an intermediate review supplies independent evidence? Our answer is that it need not: end-to-end evaluation may justify bounded deployment. Additional evidence about the process is needed only when the justification depends on claims about a reviewer acting as a safeguard, about the supposed independence of agents, or about gains specifically attributable to collaborative interaction.

A third concern is that our central formal model examines two agents giving the same answer, whereas actual agentic systems assign tasks that cannot be directly compared, exchange documents, and integrate partial products. The model is deliberately narrower than the account as a whole. It isolates the claim that agreement increases justified confidence, and applying it to a workflow with a planner, a tester, and an integrator requires first specifying the intermediate claims about correctness to which each endorsement refers.

The empirical evidence, likewise, should not be overstated. Kim et al.'s results on pairwise correlated errors do not show that sharing context necessarily worsens a multi-agent workflow, or that model diversity loses value with every advance in capability. Shared context may reduce the evidential independence of two endorsements while increasing an agent's ability to find a discrepancy, a two-sidedness that our account predicts.

A further objection is that the account asks for something that is scarcest where review by agents is most wanted. Testing a reviewing agent requires cases in which correctness has been established independently, and agents are often asked to judge one another's work precisely because no such standard is to hand. We accept the difficulty but not the conclusion that the account is therefore idle. A reviewer can be tested against known faults without the correct result being known for every task: errors can be planted in work that is otherwise sound, and what is measured is whether the reviewer approves the faulty version as readily as the sound one (Section 3.1). Evidence of that kind supports reliance only on tasks of the kinds tested (Section 6.2), and for some open-ended work, where the relevant standards cannot yet be made explicit, it may not be obtainable at all. In those cases the account does not show that review by agents is worthless. It shows that its value is unknown, and that an approval should then be treated as one more unvalidated judgment and not as confirmation (Section 7.1).

Finally, the argument draws on established work in probabilistic evidence, testimony, and software reliability. Its contribution is to show how these results bear on the specific authority claimed for distributed LLM workflows, and to turn them into questions that can be examined through measured error pathways, targeted tests, and matched comparisons, rather than assuming that organisational form itself warrants trust.

\section*{9. Conclusion}

Dividing work among LLM agents can increase capability and improve reliability. It can also spread the same mistake across a chain of specialised roles, each of which appears to offer another opportunity for scrutiny. The distinction that matters is between the separation of tasks and the separation of vulnerabilities, and nominal independence describes cases in which the first is visible but the second has not been established.

An error-relative account follows how faults arise, propagate, and are addressed, while asking what evidence an endorsement adds. Correction and corroboration are distinct: interaction can improve a result without making a later approval informative, and an endorsement can support confidence without changing the work. Formal examples show why accuracy and agreement records can leave the evidential value of endorsement undetermined. Empirical studies of shared model errors make these risks plausible while leaving multi-stage error propagation open to direct investigation.

The practical stakes are clearest when one agent vouches for another. Internal agreement can form part of a reliable oversight process, but it cannot, on its own, establish that the process is reliable. Approval earns authority through evidence that it responds appropriately to the errors it is meant to catch, within the tasks and conditions for which the system is used. A multi-agent organisation does not make a result trustworthy by resembling distributed expertise. It does so when its organisation can be shown to improve the work, to provide evidence that the result is correct, or both.

\section*{Appendix A. Proofs and clarifications}

Proof of Proposition 1 (symmetric reassurance). Since d = 1 \ensuremath{-} c \ensuremath{-} s \ensuremath{-} x \ensuremath{-} y \ensuremath{\geq} 0, substituting s = a \ensuremath{-} c and x = y = p \ensuremath{-} c gives d = 1 \ensuremath{-} a \ensuremath{-} 2p + 2c \ensuremath{\geq} 0, so c \ensuremath{\geq} (a + 2p \ensuremath{-} 1)/2. Hence c/a \ensuremath{-} p \ensuremath{\geq} (a + 2p \ensuremath{-} 1 \ensuremath{-} 2ap)/2a = (2p \ensuremath{-} 1)(1 \ensuremath{-} a)/2a \textgreater{} 0. \ensuremath{\square}

Proof of Proposition 2 (underdetermination). This follows from the five-outcome partition. With a = c + s, p\textsubscript{A} = c + x, and p\textsubscript{B} = c + y, we have s = a \ensuremath{-} c, x = p\textsubscript{A} \ensuremath{-} c, and y = p\textsubscript{B} \ensuremath{-} c.~The residual probability d = 1 \ensuremath{-} a \ensuremath{-} p\textsubscript{A} \ensuremath{-} p\textsubscript{B} + 2c must be non-negative. The remaining four terms must also be non-negative, giving max\{0,(a + p\textsubscript{A} + p\textsubscript{B} \ensuremath{-} 1)/2\} \ensuremath{\leq} c \ensuremath{\leq} min\{a,p\textsubscript{A},p\textsubscript{B}\}; if p\textsubscript{A} \textgreater{} p\textsubscript{B}, the upper bound simplifies to min\{a,p\textsubscript{B}\}. Agreement corroborates A exactly when c/a \textgreater{} p\textsubscript{A} (for a \textgreater{} 0). If a\ensuremath{\cdot}p\textsubscript{A} lies strictly between the feasible bounds, choices of c on either side generate corroborative and disconfirming distributions with identical p\textsubscript{A}, p\textsubscript{B}, and a; equality gives the neutral case. \ensuremath{\square}

Proof of Proposition 3 (result-specific underdetermination). Let W \ensuremath{\in} \{0,1\} be the correct answer with P(W=1)=P(W=0)=1/2, and let Y\ensuremath{_{1}} and Y\ensuremath{_{2}} be the agents' answers. For \ensuremath{\theta} \ensuremath{\in} {[}1/2,3/4{]}, define the conditional joint-output probabilities as follows (where 11 denotes Y\ensuremath{_{1}}=Y\ensuremath{_{2}}=1): Given W=1: ~ P(11 \textbar{} W=1)=\ensuremath{\theta}; ~ P(00 \textbar{} W=1)=\ensuremath{\theta}\ensuremath{-}1/2; ~ P(10 \textbar{} W=1)=P(01 \textbar{} W=1)=3/4\ensuremath{-}\ensuremath{\theta}. Given W=0: ~ P(11 \textbar{} W=0)=3/4\ensuremath{-}\ensuremath{\theta}; ~ P(00 \textbar{} W=0)=5/4\ensuremath{-}\ensuremath{\theta}; ~ P(10 \textbar{} W=0)=P(01 \textbar{} W=0)=\ensuremath{\theta}\ensuremath{-}1/2. For every \ensuremath{\theta} these are valid distributions and each agent has sensitivity and specificity 3/4. For every \ensuremath{\theta} the unlabelled frequencies are identical: P(11)=P(00)=3/8 and P(10)=P(01)=1/8. Yet P(W=1 \textbar{} Y\ensuremath{_{1}}=1)=3/4, while P(W=1 \textbar{} Y\ensuremath{_{1}}=1,Y\ensuremath{_{2}}=1)=4\ensuremath{\theta}/3. Agreement therefore lowers confidence to 2/3 at \ensuremath{\theta}=1/2, adds no evidence at \ensuremath{\theta}=9/16, and raises confidence to 1 at \ensuremath{\theta}=3/4. The agents' stipulated accuracy and unlabelled joint-output data are identical in all three cases. \ensuremath{\square}

Proof of Proposition 4 (reference-class reversal). This is witnessed by the reference-class construction in Table 2: within class L an agreed answer is correct with probability 0.25, which is below each agent's accuracy of 0.30 on that class, whereas in the pooled data an agreed answer is correct with probability 0.864, which is above the pooled accuracy of 0.82. The pooled figures are fixed by the class figures and their weights, yet they reveal neither that class L exists nor that the relationship is reversed within it. \ensuremath{\square}

Proof of Proposition 5 (screening off). This is immediate from conditional independence: if W is independent of Y\ensuremath{_{2}} given Y\ensuremath{_{1}} and U, then P(W \textbar{} Y\ensuremath{_{1}},Y\ensuremath{_{2}},U)=P(W \textbar{} Y\ensuremath{_{1}},U) wherever the conditional quantities are defined. \ensuremath{\square}

A note on scope. The propositions are deliberately elementary. They establish what can and cannot be inferred in the two-agent case, and they are not offered as general results about arbitrary multi-step workflows.

A model of partial deference (Section 4.6). Suppose B sees A's answer and adopts it with probability \ensuremath{\delta}\ensuremath{_{1}} when A is correct and with probability \ensuremath{\delta}\ensuremath{_{0}} when A is wrong, and otherwise reaches its own conclusion, which agrees with A's with probabilities q\ensuremath{_{1}} and q\ensuremath{_{0}} respectively. The likelihood ratio for agreement is then LR = {[}\ensuremath{\delta}\ensuremath{_{1}} + (1 \ensuremath{-} \ensuremath{\delta}\ensuremath{_{1}})q\ensuremath{_{1}}{]} / {[}\ensuremath{\delta}\ensuremath{_{0}} + (1 \ensuremath{-} \ensuremath{\delta}\ensuremath{_{0}})q\ensuremath{_{0}}{]}. When \ensuremath{\delta}\ensuremath{_{1}} = \ensuremath{\delta}\ensuremath{_{0}} = \ensuremath{\delta}, the ratio moves towards one as \ensuremath{\delta} grows with q\ensuremath{_{1}} and q\ensuremath{_{0}} held fixed, so that B's agreement becomes less informative. When B is sufficiently more likely to adopt A's answer when A is wrong than when A is correct, the ratio falls below one.

\clearpage
\section*{References}
\begingroup\fontsize{9.8}{12}\selectfont\setlength{\parskip}{2pt}\setlength{\parindent}{0pt}\everypar{\hangindent=13pt\hangafter=1}

Avizienis, A. (1985). The N-version approach to fault-tolerant software. \emph{IEEE Transactions on Software Engineering}, SE-11(12), 1491--1501.

Bara, M. (2026). Epistemic Sybil resistance: Multiplying AI agents without multiplying evidence. arXiv:2609.01873.

Barr, E. T., Harman, M., McMinn, P., Shahbaz, M., \& Yoo, S. (2015). The oracle problem in software testing: A survey. \emph{IEEE Transactions on Software Engineering}, 41(5), 507--525.

Bommasani, R., Creel, K. A., Kumar, A., Jurafsky, D., \& Liang, P. (2022). Picking on the same person: Does algorithmic monoculture lead to outcome homogenization? In \emph{Advances in Neural Information Processing Systems 35}.

Bovens, L., \& Hartmann, S. (2003). \emph{Bayesian Epistemology}. Oxford University Press.

Bowman, S. R., Hyun, J., Perez, E., et al. (2022). Measuring progress on scalable oversight for large language models. arXiv:2211.03540. \url{https://arxiv.org/abs/2211.03540}

Cemri, M., Pan, M. Z., Yang, S., Agrawal, L. A., Chopra, B., Tiwari, R., Keutzer, K., Parameswaran, A., Klein, D., Ramchandran, K., Zaharia, M., Gonzalez, J. E., \& Stoica, I. (2025). Why do multi-agent LLM systems fail? In \emph{Advances in Neural Information Processing Systems 38} (Datasets and Benchmarks Track). arXiv:2503.13657. \url{https://arxiv.org/abs/2503.13657v3}

Choi, H. K., Zhu, X., \& Li, S. (2025). Debate or vote: Which yields better decisions in multi-agent large language models? In \emph{Advances in Neural Information Processing Systems 38}. \url{https://proceedings.neurips.cc/paper_files/paper/2025/hash/934252acd87f254d5d4672fbde283bd2-Abstract-Conference.html}

Creel, K., \& Hellman, D. (2022). The algorithmic Leviathan: Arbitrariness, fairness, and opportunity in algorithmic decision-making systems. Canadian Journal of Philosophy, 52(1), 26--43. \url{https://doi.org/10.1017/can.2022.3}

Dietrich, F., \& Spiekermann, K. (2013). Independent opinions? On the causal foundations of belief formation and jury theorems. \emph{Mind}, 122(487), 655--685.

Eckhardt, D. E., \& Lee, L. D. (1985). A theoretical basis for the analysis of multiversion software subject to coincident errors. \emph{IEEE Transactions on Software Engineering}, SE-11(12), 1511--1517.

Goel, S., Strüber, J., Auzina, I. A., Chandra, K. K., Kumaraguru, P., Kiela, D., Prabhu, A., Bethge, M., \& Geiping, J. (2025). Great models think alike and this undermines AI oversight. In \emph{Proceedings of the 42nd International Conference on Machine Learning} (PMLR 267, pp.~19621--19678). \url{https://proceedings.mlr.press/v267/goel25b.html}

Goldman, A. I. (2001). Experts: Which ones should you trust? \emph{Philosophy and Phenomenological Research}, 63(1), 85--110.

Gottweis, J., Weng, W.-H., Daryin, A., et al. (2025). Towards an AI co-scientist. arXiv:2502.18864.

Greenblatt, R., Shlegeris, B., Sachan, K., \& Roger, F. (2024). AI control: Improving safety despite intentional subversion. In \emph{Proceedings of the 41st International Conference on Machine Learning}.

Ha, S., \& Mitchell, M. (2026). Beyond correctness: Distance-based social dynamics of multi-agent debate. In \emph{Proceedings of the 43rd International Conference on Machine Learning} (PMLR 306, pp.~39080--39107).

Hammond, L., Chan, A., Clifton, J., et al.~(2025). \emph{Multi-Agent Risks from Advanced AI} (Cooperative AI Foundation Technical Report \#1). arXiv:2502.14143.

Hirsch, E., Wan, D., Wang, H., Stengel-Eskin, E., Bansal, M., \& Dagan, I. (2026). Who is the agent to blame? Localizing faithfulness and citation mistakes in agentic deep research. In Proceedings of the 2026 Conference on Empirical Methods in Natural Language Processing (pp. 38261--38286). Association for Computational Linguistics. \url{https://aclanthology.org/2026.emnlp-main.1681/}

Huang, J., Chen, X., Mishra, S., Zheng, H. S., Yu, A. W., Song, X., \& Zhou, D. (2024). Large language models cannot self-correct reasoning yet. In \emph{International Conference on Learning Representations}.

Irving, G., Christiano, P., \& Amodei, D. (2018). AI safety via debate. arXiv:1805.00899. \url{https://arxiv.org/abs/1805.00899}

Kamoi, R., Zhang, Y., Zhang, N., Han, J., \& Zhang, R. (2024). When can LLMs actually correct their own mistakes? A critical survey of self-correction of LLMs. \emph{Transactions of the Association for Computational Linguistics}, 12.

Kao, J. (2026). \emph{Verification independence for agentic AI: Designing review beyond self-correction and multi-agent agreement} (Working Paper, Version 1.1). SSRN. \url{https://papers.ssrn.com/sol3/papers.cfm?abstract_id=7515259}

Kenton, Z., Siegel, N. Y., Kramár, J., Brown-Cohen, J., Albanie, S., Bulian, J., Agarwal, R., Lindner, D., Tang, Y., Goodman, N. D., \& Shah, R.~(2024). On scalable oversight with weak LLMs judging strong LLMs. In \emph{Advances in Neural Information Processing Systems 37}.

Khan, A., Hughes, J., Valentine, D., Ruis, L., Sachan, K., Radhakrishnan, A., Grefenstette, E., Bowman, S. R., Rocktäschel, T., \& Perez, E. (2024). Debating with more persuasive LLMs leads to more truthful answers. In Proceedings of the 41st International Conference on Machine Learning (PMLR 235, pp. 23662--23733). \url{https://proceedings.mlr.press/v235/khan24a.html}

Kim, E., Garg, A., Peng, K., \& Garg, N. (2025). Correlated errors in large language models. In \emph{Proceedings of the 42nd International Conference on Machine Learning} (PMLR 267, pp.~30038--30066).

Kleinberg, J., \& Raghavan, M. (2021). Algorithmic monoculture and social welfare. \emph{Proceedings of the National Academy of Sciences}, 118(22), e2018340118.

Knight, J. C., \& Leveson, N. G. (1986). An experimental evaluation of the assumption of independence in multiversion programming. \emph{IEEE Transactions on Software Engineering}, SE-12(1), 96--109.

Konstantinou, M., Degiovanni, R., \& Papadakis, M. (2024). Do LLMs generate test oracles that capture the actual or the expected program behaviour? arXiv:2410.21136.

Lackey, J. (2013). Disagreement and belief dependence: Why numbers matter. In D. Christensen \& J. Lackey (Eds.), \emph{The Epistemology of Disagreement: New Essays}. Oxford University Press.

Li, D., Sun, R., Huang, Y., Zhong, M., Jiang, B., Han, J., Zhang, X., Wang, W., \& Liu, H. (2026). Preference leakage: A contamination problem in LLM-as-a-judge. In \emph{International Conference on Learning Representations}. \href{https://proceedings.iclr.cc/paper_files/paper/2026/hash/6297baf3f5c98146b62dd3a1bffe068e-Abstract-Conference.html}{ICLR proceedings page}

Li, H., \& Hai, M. (2026). State-dependent error correlations shape voting thresholds in committees of AI agents. arXiv:2607.23931.

Littlewood, B., \& Miller, D. R. (1989). Conceptual modeling of coincident failures in multiversion software. \emph{IEEE Transactions on Software Engineering}, 15(12), 1596--1614.

Lu, C., Lu, C., Lange, R. T., Yamada, Y., Hu, S., Foerster, J., Ha, D., \& Clune, J. (2026). Towards end-to-end automation of AI research. \emph{Nature}, 651(8107), 914--919.

Motwani, S. R., Baranchuk, M., Strohmeier, M., Bolina, V., Torr, P. H. S., Hammond, L., \& Schroeder de Witt, C.~(2024). Secret collusion among AI agents: Multi-agent deception via steganography. In \emph{Advances in Neural Information Processing Systems 37}.

Nissenbaum, H. (1996). Accountability in a computerized society. \emph{Science and Engineering Ethics}, 2(1), 25--42.

Panickssery, A., Bowman, S. R., \& Feng, S. (2024). LLM evaluators recognize and favor their own generations. In \emph{Advances in Neural Information Processing Systems 37}. \url{https://papers.nips.cc/paper_files/paper/2024/hash/7f1f0218e45f5414c79c0679633e47bc-Abstract-Conference.html}

Qian, C., Liu, W., Liu, H., Chen, N., Dang, Y., Li, J., Yang, C., Chen, W., Su, Y., Cong, X., Xu, J., Li, D., Liu, Z., \& Sun, M. (2024). ChatDev: Communicative agents for software development. In \emph{Proceedings of the 62nd Annual Meeting of the Association for Computational Linguistics (Volume 1: Long Papers)} (pp. 15174--15186). Association for Computational Linguistics.

Sharma, M., Tong, M., Korbak, T., Duvenaud, D., Askell, A., Bowman, S. R., et al.~(2024). Towards understanding sycophancy in language models. In \emph{International Conference on Learning Representations}.

Simpson, E. H. (1951). The interpretation of interaction in contingency tables. \emph{Journal of the Royal Statistical Society: Series B (Methodological), 13}(2), 238--241.

Souza, R., Gueroudji, A., DeWitt, S., Rosendo, D., Ghosal, T., Ross, R., Balaprakash, P., \& Ferreira da Silva, R. (2025). PROV-AGENT: Unified provenance for tracking AI agent interactions in agentic workflows. In \emph{Proceedings of the 2025 IEEE International Conference on e-Science (eScience 2025)} (pp. 467--473). IEEE. \url{https://doi.org/10.1109/eScience65000.2025.00093}

Thompson, D. F. (1980). Moral responsibility of public officials: The problem of many hands. \emph{American Political Science Review}, 74(4), 905--916.

Wang, Y., Zhang, J., Wu, Z., Cai, T., Liu, Z., Sun, Z., Zheng, M., Dong, M., Qiu, Y.-X., Yin, X., \& Zhu, Y. (2026). From agent traces to trust: A survey of evidence tracing and execution provenance in LLM agents. arXiv:2606.04990.

Wynn, A., Satija, H., \& Hadfield, G. (2025). Talk isn't always cheap: Understanding failure modes in multi-agent debate. arXiv:2509.05396.

Yao, B., Chao, S., Du, W., He, J., Su, H., Zhang, Y., Swamy, S., \& Qi, Y. (2025). Peacemaker or troublemaker: How sycophancy shapes multi-agent debate. arXiv:2509.23055. \url{https://arxiv.org/abs/2509.23055}

Zhao, J., Zhou, S., \& Cohen, E. (2026). Evaluating and mitigating the misguidance effect of buggy code in LLM-generated unit tests. Proceedings of the ACM on Software Engineering, 3(ISSTA), Article ISSTA113, 2589--2612. \url{https://doi.org/10.1145/3832204}

Zheng, L., Chiang, W.-L., Sheng, Y., et al. (2023). Judging LLM-as-a-judge with MT-Bench and Chatbot Arena. In Advances in Neural Information Processing Systems 36 (Datasets and Benchmarks Track). \url{https://arxiv.org/abs/2306.05685}

\endgroup

\end{document}